\documentclass[10pt,conference,a4paper]{IEEEtran}
\IEEEoverridecommandlockouts

\usepackage{cite}
\usepackage[protrusion=false]{microtype}
\usepackage{amsmath,amssymb}
\usepackage{amsthm}
\usepackage{graphicx}
\usepackage{booktabs}
\usepackage{tikz}
\usepackage{pgfplots}
\usepackage{balance}
\usepackage{url}
\usepackage[caption=false]{subfig}
\usepgfplotslibrary{groupplots}
\pgfplotsset{compat=1.17}
\usetikzlibrary{positioning,fit,calc}

\makeatletter
\renewcommand{\@listi}{\leftmargin\leftmargini
  \topsep 2pt plus 1pt minus 1pt
  \parsep 0pt
  \itemsep 2pt plus 1pt minus 1pt}
\let\@listI\@listi
\makeatother

\newcommand{\SF}{\mbox{SliceForge}}

\begin{document}
\raggedbottom
\setlength{\abovedisplayskip}{6pt plus 2pt minus 2pt}
\setlength{\belowdisplayskip}{6pt plus 2pt minus 2pt}

\title{SliceForge: ILP-Based Slice-Granular\\Multiplier Synthesis for FPGAs}

\author{\IEEEauthorblockN{Shangshang Yao\IEEEauthorrefmark{2}\IEEEauthorrefmark{1}%
\thanks{$^{*}$Corresponding author: Yaoshangshang96@outlook.com},
Ruoxi Wang\IEEEauthorrefmark{3}, Kunlong Li\IEEEauthorrefmark{4},
Huidong Ji\IEEEauthorrefmark{4}, Zuoning Chen\IEEEauthorrefmark{5}}
\IEEEauthorblockA{\IEEEauthorrefmark{2}Information Engineering University,
Zhengzhou, China\\
\IEEEauthorrefmark{3}National University of Defense Technology, Changsha,
China\\
\IEEEauthorrefmark{4}Fudan University, Shanghai, China\\
\IEEEauthorrefmark{5}Jiangnan Institute of Computing Technology, Wuxi, China}}

\maketitle

\newcommand{\densitylo}{2.0}
\newcommand{\densityhi}{3.5}
\newcommand{\sfdensity}{3.6}
\newcommand{\worstunderpredict}{100\%}
\newcommand{\mainslicegain}{30\%}
\newcommand{\maincpdgain}{17\%}
\newcommand{\sumwidths}{$W\ge8$}
\newcommand{\vendslicegain}{34\%}
\newcommand{\vendcpdcost}{18\%}
\newcommand{\vendspeedslicegain}{41\%}
\newcommand{\vendfslicegain}{16\%}
\newcommand{\vendfcpd}{3\%}
\newcommand{\vendadpgain}{21\%}
\newcommand{\vendfadpgain}{17\%}
\newcommand{\scalewmax}{$W{=}24$}
\newcommand{\widelimit}{two hours}
\newcommand{\scalecpdlo}{11\%}
\newcommand{\scalecpdhi}{21\%}
\newcommand{\scaledeepw}{$W{=}24$}
\newcommand{\scaledeepbefore}{19\%}
\newcommand{\scaledeepafter}{11\%}
\newcommand{\fidelitybig}{4\%}
\newcommand{\norlocpenalty}{6\%}
\newcommand{\fourbyfour}{$4{\times}4$}
\newcommand{\bwfourlut}{12}
\newcommand{\bwfourslice}{6}
\newcommand{\sffourfslice}{3}
\newcommand{\ablwidths}{$W{=}8$ to $W{=}24$}
\newcommand{\objgain}{1\%}
\newcommand{\rpmgain}{4\%}
\newcommand{\libgain}{37\%}
\newcommand{\bwsixteenarea}{23\%}
\newcommand{\bwsixteenslow}{11\%}
\newcommand{\bwsixteenfast}{12\%}
\newcommand{\runjitter}{3\%}
\newcommand{\accelgain}{29\%}
\newcommand{\accelvsbest}{13\%}
\newcommand{\accelspread}{6\%}
\newcommand{\accelfastgain}{19\%}

\newcommand{\ilplatcpdlo}{11\%}
\newcommand{\ilplatcpdhi}{31\%}
\newcommand{\ilplatlutlo}{9\%}
\newcommand{\ilplatluthi}{13\%}
\newcommand{\flatslicegain}{14\%}
\newcommand{\flatcpdgain}{13\%}
\newcommand{\usdslicegain}{39\%}
\newcommand{\svDipS}{30--31\%}
\newcommand{\svDipC}{14--18\%}
\newcommand{\svFipS}{10--12\%}
\newcommand{\svFipC}{7--10\%}
\newcommand{\usDipS}{39\%}
\newcommand{\usDipC}{12--15\%}
\newcommand{\usFipS}{22--23\%}
\newcommand{\usFipC}{9--17\%}
\newcommand{\usFlatS}{31--32\%}
\newcommand{\anytimetext}{At $W{=}16$, the solver reaches its final 46-slice incumbent after 13\,s of the 900-second budget. The remaining time only raises the bound, which excludes solutions below 45 slices.}

\newcommand{\floorboxbase}{$66{\times}58$}
\newcommand{\floorbox}{$42{\times}49$}
\newcommand{\floorboxratio}{54\%}

\begin{abstract}
FPGA soft multipliers are typically synthesised by compressor-tree optimisers
that minimise look-up tables (LUTs), although devices allocate logic in
\emph{slices}, each coupling its LUT sites to one carry chain and a fixed
output budget. On a Virtex-7 device, two \fourbyfour{} multipliers with
\emph{identical} LUT counts occupy \bwfourslice{} and \sffourfslice{}
slices. We present \SF{}, which uses the slice as both its cost unit and the
basis of its arithmetic library. From an exact slice model, it derives a
library of SliceTiles, solves a single integer linear program that jointly
tiles partial products, schedules compression and accounts for packing, and
emits a relatively placed macro that preserves the selected packing. On
Virtex-7, the dense variant occupies \vendslicegain{} fewer slices than the
LUT-based Vivado IP core at \vendcpdcost{} higher critical-path delay, and
\mainslicegain{} fewer than a state-of-the-art LUT-based ILP at
\maincpdgain{} lower delay. The fast variant occupies \vendfslicegain{}
fewer slices than the IP core at \vendfcpd{} lower delay. The gains hold on
three further 7-series devices and grow on UltraScale+, where an eight-site
slice model saves \usdslicegain{} of the IP core's slices. \SF{} also
reduces a CNN accelerator's slice count by \accelgain{}. The code is available at
\url{https://github.com/yaoss96/SliceForge}.
\end{abstract}


\section{Introduction}

Hard DSP blocks are limited in number and fixed in location~\cite{pirdsp}.
Applications requiring many small multiplications --- quantised neural network
accelerators~\cite{finnr}, image and video pipelines, and approximate-computing
kernels~\cite{dacapprox} --- often rely on soft multipliers implemented in the
general logic fabric. A substantial body of work addresses their
optimisation~\cite{smapproxlib,bwmult,iccad25,kummkappauf18}.

Prior work typically optimises \emph{Area\,[LUT]}, the number of look-up
tables in the compressor tree and final adder, a convention inherited from
technology mapping. A subsequent packing step
groups the mapped LUTs into the device's logic
clusters~\cite{vtr8,boutros21}, the slices~\cite{ug474}, and a design's area
cost is the number of slices it occupies.

\begin{figure}[!t]
\centering
\begin{tikzpicture}
\definecolor{mBw}{HTML}{A9B18F}
\definecolor{mIlp}{HTML}{8D9DB6}
\definecolor{mSfd}{HTML}{B5766B}
\definecolor{mSfdn}{HTML}{CBAAA3}
\definecolor{mSff}{HTML}{D8B08C}
\definecolor{mSm}{HTML}{BFAE9B}
\begin{groupplot}[
  group style={group size=3 by 1,horizontal sep=0.60cm},
  ybar,width=0.436\columnwidth,height=3.25cm,
  enlarge x limits=0.26,ymin=0,
  symbolic x coords={4,8,16},xtick=data,
  tick label style={font=\scriptsize},
  ymajorgrids,grid style={black!12}]
\nextgroupplot[ybar,bar width=4.2pt,legend image code/.code={\draw[#1,draw=black!55] (0cm,-0.075cm) rectangle (0.24cm,0.075cm);},legend style={font=\scriptsize,draw=none,fill=none,at={(1.75,1.12)},anchor=south,legend columns=3,/tikz/every even column/.append style={column sep=4pt}},ymax=1.7,ytick={0,0.5,1,1.5},xlabel={(a) LUT sites, rel.},xlabel style={font=\scriptsize,yshift=2pt}]
\addplot[fill=mBw,draw=black!55] coordinates {(4,1.000) (8,1.000) (16,1.015)};
\addlegendentry{Ullah~\cite{bwmult}}
\addplot[fill=mSm,draw=black!55] coordinates {(4,1.000) (8,1.077) (16,1.172)};
\addlegendentry{SMApproxLib~\cite{smapproxlib}}
\addplot[fill=mIlp,draw=black!55] coordinates {(4,1.083) (8,1.058) (16,1.000)};
\addlegendentry{ILP-LUT~\cite{iccad25}}
\nextgroupplot[ybar,bar width=4.2pt,ymax=1.7,ytick={0,0.5,1,1.5},xlabel={(b) slices, rel.},xlabel style={font=\scriptsize,yshift=2pt}]
\addplot[fill=mBw,draw=black!55] coordinates {(4,1.500) (8,1.062) (16,1.000)};
\addplot[fill=mSm,draw=black!55] coordinates {(4,1.250) (8,1.000) (16,1.164)};
\addplot[fill=mIlp,draw=black!55] coordinates {(4,1.000) (8,1.125) (16,1.033)};
\nextgroupplot[ybar,bar width=4.2pt,ymax=4.8,ytick={0,2,4},xlabel={(c) LUT per slice},xlabel style={font=\scriptsize,yshift=2pt}]
\addplot[fill=mBw,draw=black!55] coordinates {(4,2.00) (8,3.06) (16,3.38)};
\addplot[fill=mSm,draw=black!55] coordinates {(4,2.40) (8,3.50) (16,3.35)};
\addplot[fill=mIlp,draw=black!55] coordinates {(4,3.25) (8,3.06) (16,3.22)};
\draw[dashed,black!65,line width=.5pt] ({rel axis cs:0,0}|-{axis cs:4,4}) -- ({rel axis cs:1,0}|-{axis cs:4,4});
\end{groupplot}
\end{tikzpicture}
\caption{Published soft multipliers on a Virtex-7 device: LUT sites, occupied
slices (both normalised to the best design at each width), and LUTs per slice.
The first two panels yield different rankings. At $W{=}4$, the two designs
with the fewest LUTs occupy the most slices.}
\label{fig:motiv}
\end{figure}
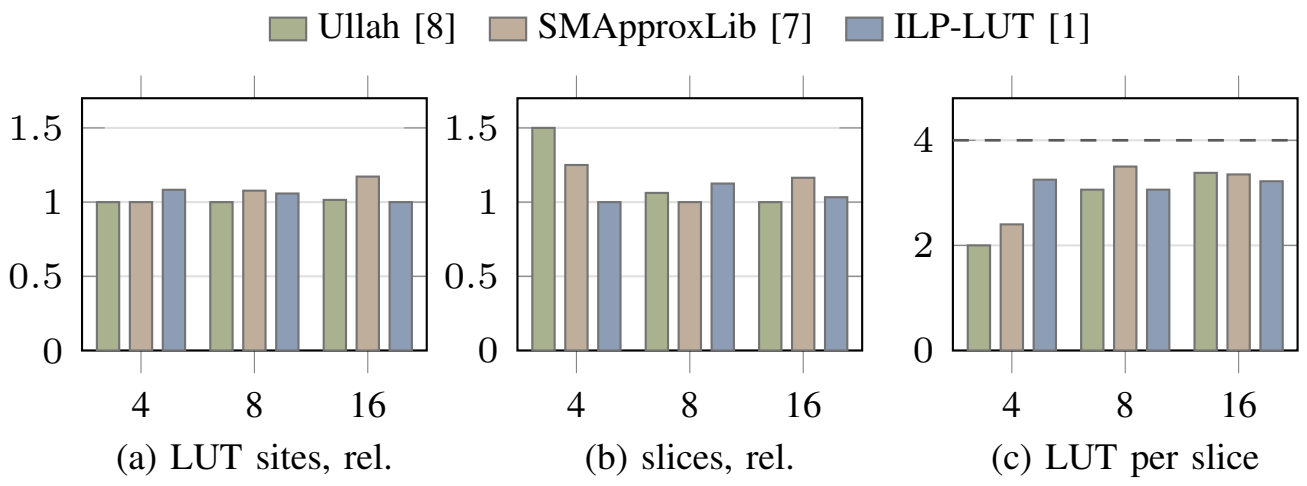

LUT and slice counts are not proportional. Fig.~\ref{fig:motiv} compares three
published generators implemented on the same device with the same flow.
LUT-optimised designs occupy only \densitylo{}--\densityhi{} of the four LUT
sites per slice, so occupied area can exceed a LUT/4 estimate by up to
\worstunderpredict{}, and equal LUT counts can hide different slice costs:
at $W{=}4$, the design of Ullah \emph{et al.}~\cite{bwmult} and \SF{}-F use
the same \bwfourlut{} LUT sites, yet occupy \bwfourslice{} and
\sffourfslice{} slices.

This discrepancy arises because a slice's LUT sites, carry chain and output
pins are coupled~\cite{ug474}: each used carry stage is tied to a specific
LUT site and shares that site's few output pins. A
compressor tree that ignores these constraints leaves slices underutilised,
and the vendor packer can no longer change its arithmetic structure. \SF{}
uses slice legality to guide synthesis from library construction through
optimisation to placement. Our contributions are:

\begin{itemize}
\item An exact slice model (Sec.~\ref{sec:model}), expressed as three rules,
and a \emph{SliceTile} library derived from it (Sec.~\ref{sec:library}). The
library includes two carry-chain tiles using one site per column: a
\emph{dense} tile (\SF{}-D) and a \emph{fast} tile (\SF{}-F), offering an
area/delay trade-off.
\item A single integer linear program (ILP) (Sec.~\ref{sec:ilp}) that jointly
tiles the partial-product array and schedules compression with a slice-based
cost. A closed-form optimal packing of library tiles (Lemma~\ref{lem:pack})
eliminates the need for tile-to-slice assignment variables.
\item An implementation flow (Sec.~\ref{sec:eval}) that emits the modelled
packing as a relatively placed macro, keeping measured and modelled slice
counts within \fidelitybig{} for \sumwidths{}.
\end{itemize}

We compare against three published
generators~\cite{iccad25,smapproxlib,bwmult} and both settings of the Vivado
IP multiplier core, using single instances and the processing-element (PE)
array of an open-source CNN accelerator~\cite{dnnweaver}. An ablation
isolates the effects of the library, objective and packing
(Sec.~\ref{sec:ablation}). \SF{}-D occupies \vendslicegain{} fewer slices
than the IP core at \vendcpdcost{} higher delay, and \mainslicegain{} fewer
than the LUT-based ILP, while reducing the latter's critical-path delay by
\maincpdgain{}. The gains hold on three further 7-series devices and grow on
two UltraScale+ devices, to which \SF{} is ported by changing only the slice
width and the carry primitive (Sec.~\ref{sec:devices}).

\section{Background and Motivation}
\label{sec:model}

\begin{figure}[t]
\centering
\includegraphics[width=\columnwidth]{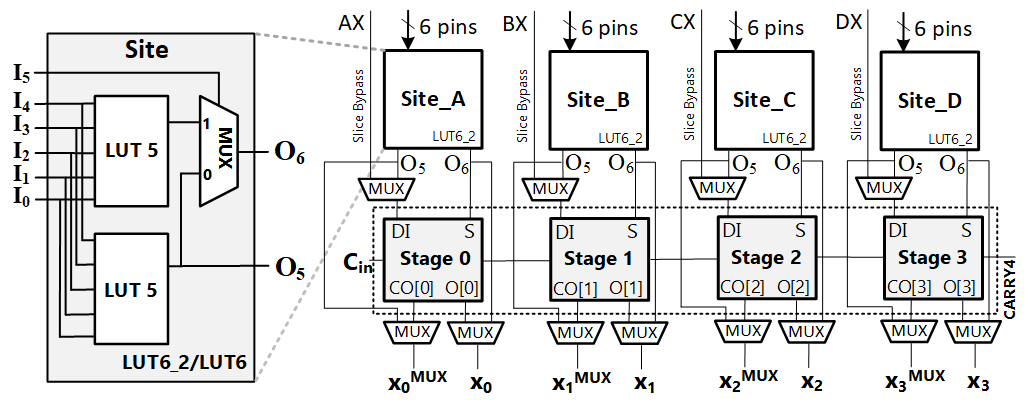}
\caption{Arithmetic core of a 7-series SLICEL: one LUT site (left) and the
four sites of a slice with their \texttt{CARRY4} (right). Rules R1--R3
constrain the three multiplexers at each site.}
\label{fig:slice}
\end{figure}

\subsection{Multipliers as bit heaps}

An unsigned $W_a{\times}W_b$ multiplier sums the $W_aW_b$ partial products
$a_ib_j$ of weight $2^{i+j}$. Grouped by weight, they form a \emph{bit heap}
of $N=W_a+W_b$ columns. A compressor tree reduces
the heap level by level, each compressor re-emitting the sum of some bits as
fewer bits of higher weight (a full adder turns three bits of a column into
two), until one bit per column remains. On an FPGA, each compressor is a set
of LUT functions, possibly using the carry chain, and ILP formulations choose
the compressors optimally for a given cost
model~\cite{kummkappauf18,boettcher23,iccad25}. \SF{} keeps this formulation
and changes the building blocks and their cost.

\subsection{The slice structure}
\label{sec:slice}

Three properties of the SLICEL~\cite{ug474} (Fig.~\ref{fig:slice})
underpin the proposed model.

\begin{list}{}{\setlength{\leftmargin}{1.1em}\setlength{\itemindent}{-1.1em}
\setlength{\itemsep}{2pt}\setlength{\parsep}{0pt}\setlength{\topsep}{2pt}\setlength{\partopsep}{0pt}}
\item[]\textbf{R1 (function budget).} A LUT site is a 6-input LUT built from two
5-input halves selected by \texttt{I5}. It implements \emph{either} one
arbitrary function of six inputs on \texttt{O6}, \emph{or} two arbitrary
functions on \texttt{O6} and \texttt{O5} whose combined support contains at
most five signals, with \texttt{I5} tied off.
\item[]\textbf{R2 (carry coupling).} Stage $k$ of the \texttt{CARRY4} takes its
propagate input $S[k]$ from the \texttt{O6} output of LUT site $k$
\emph{of the same slice}. Its data input $DI[k]$ is selected from the
\texttt{O5} output of that same site or from the slice bypass input
$AX$--$DX$. A used carry stage therefore consumes a specific LUT site. An
unused stage leaves that site available, with $S[k]$ driven by the function
assigned to the site.
\item[]\textbf{R3 (output budget).} We model two output channels per site,
matching Fig.~\ref{fig:slice}: $x_k$ carries \texttt{O6} or the carry sum
$O[k]$, and $x_k^{\mathrm{MUX}}$ carries \texttt{O5} or the carry-out
$CO[k]$. A site whose \texttt{O6} drives $S[k]$ can thus still emit its sum
and its \texttt{O5} output. In the routed designs, such a sum leaves through
the site's unused storage element.
\end{list}

Together, R1--R3 make the cost of an arithmetic structure depend on the
\emph{sites} needed to legally group its functions and the slices reserved
by its carry chains. UltraScale+ slices obey the same rules with eight sites
per \texttt{CARRY8}~\cite{ug574}.

\subsection{Prior FPGA multiplier synthesis}

ILP is a dominant formulation for compressor-tree synthesis. Kumm and
Kappauf~\cite{kummkappauf18} optimise over generalised counters and
carry-chain adders with a LUT cost. B\"ottcher and
Kumm~\cite{boettcher23,boettcher24} integrate tiling, compression and the
final adder into one ILP. Yao \emph{et al.}~\cite{iccad25} add carry-chain
compressors and a depth parameter that trades area for latency. Their method
is our ILP-LUT baseline. Hand-designed libraries use the same metric:
SMApproxLib~\cite{smapproxlib} builds $n{\times}n$ multipliers from
$4{\times}4$ blocks, an approximate variant shortens their carry
chain~\cite{dacapprox}, and Ullah \emph{et al.}~\cite{bwmult} fold the AND
array into the adder LUTs of a carry-chain array. Other designs are
carry-aware~\cite{awais23}, application-specific~\cite{appaxo} or tailored to
FP8~\cite{fp8approx}, and de~Dinechin and Kumm~\cite{dinechinkumm24} survey
the field. All count LUTs
and leave slice allocation to the packer, which groups the mapped LUTs into
slices after technology mapping~\cite{vtr8}. Other work changes the logic
block itself~\cite{boutrosmath,luxor}. \SF{} instead moves the packing
constraints of the existing slice into the generator, where the arithmetic
can still change. Two effects explain the low utilisation in
Fig.~\ref{fig:motiv}. A chain of $L$ stages reserves $\lceil L/4\rceil$
slices whether or not it fills them, and LUT objectives favour short chains
by pricing a chain cell like any other LUT. Moreover, by R2 the packer
cannot fill the unused sites of a carry slice without driving their
propagate inputs.

\section{The SliceTile Library}
\label{sec:library}

The library fixes the building blocks available to the ILP and their exact
cost in LUT sites: sub-product tiles generate the heap and absorb the AND
array, column compressors reduce one column, and carry-chain tiles reduce
many columns at once and perform the final addition.

\subsection{Definitions and combinational tiles}

The heap holds two kinds of entry. A \emph{raw product pair} is an
uncomputed product $a_ib_j$, fed to a LUT as its two operand bits. It
consumes two LUT inputs, and the AND is absorbed into the consuming
function. A \emph{heap bit} is a computed signal and consumes one input. A
\emph{SliceTile} is an arithmetic structure with a legal assignment of its
functions to LUT sites under R1--R3. It has known site and carry-stage counts
but need not fill a slice (Sec.~\ref{sec:pack}). The library is enumerated
rather than designed by hand: for each candidate, a maximum matching pairs
outputs whose combined support fits within five inputs (R1), yielding the
exact site count.

A \emph{sub-product tile} $r{\times}s$ reads $r$ bits of $a$ and $s$ bits of
$b$, where $r+s\le 6$, and emits the sub-product $a_{[r]}\cdot b_{[s]}$ as
$\lfloor\log_2((2^r-1)(2^s-1))\rfloor+1$ heap entries in consecutive columns,
without exposing the AND array. The largest useful tiles are $3{\times}3$
(nine product bits) and $4{\times}2$ (eight), each producing six outputs in
five sites. R1 sets this bound, because four of the $3{\times}3$ tile's six
outputs depend on all six inputs. Larger regions exceed a site's fan-in and
are covered by smaller tiles feeding compressors. A \emph{column compressor}
consuming $m$ raw product pairs and $g$ heap bits from one column requires
$2m+g\le 6$ inputs and emits $\lceil\log_2(m+g+1)\rceil$ bits. All $13$
combinations of $(m,g)$ permitted by R1 are included, and the best remove one
heap bit per site, e.g.\ $(2,1)$ and $(0,5)$. Which one fits depends on the
raw products left in a column, so the ILP selects compressors per column and
level.

\begin{figure}[t]
\centering
\includegraphics[width=0.86\columnwidth]{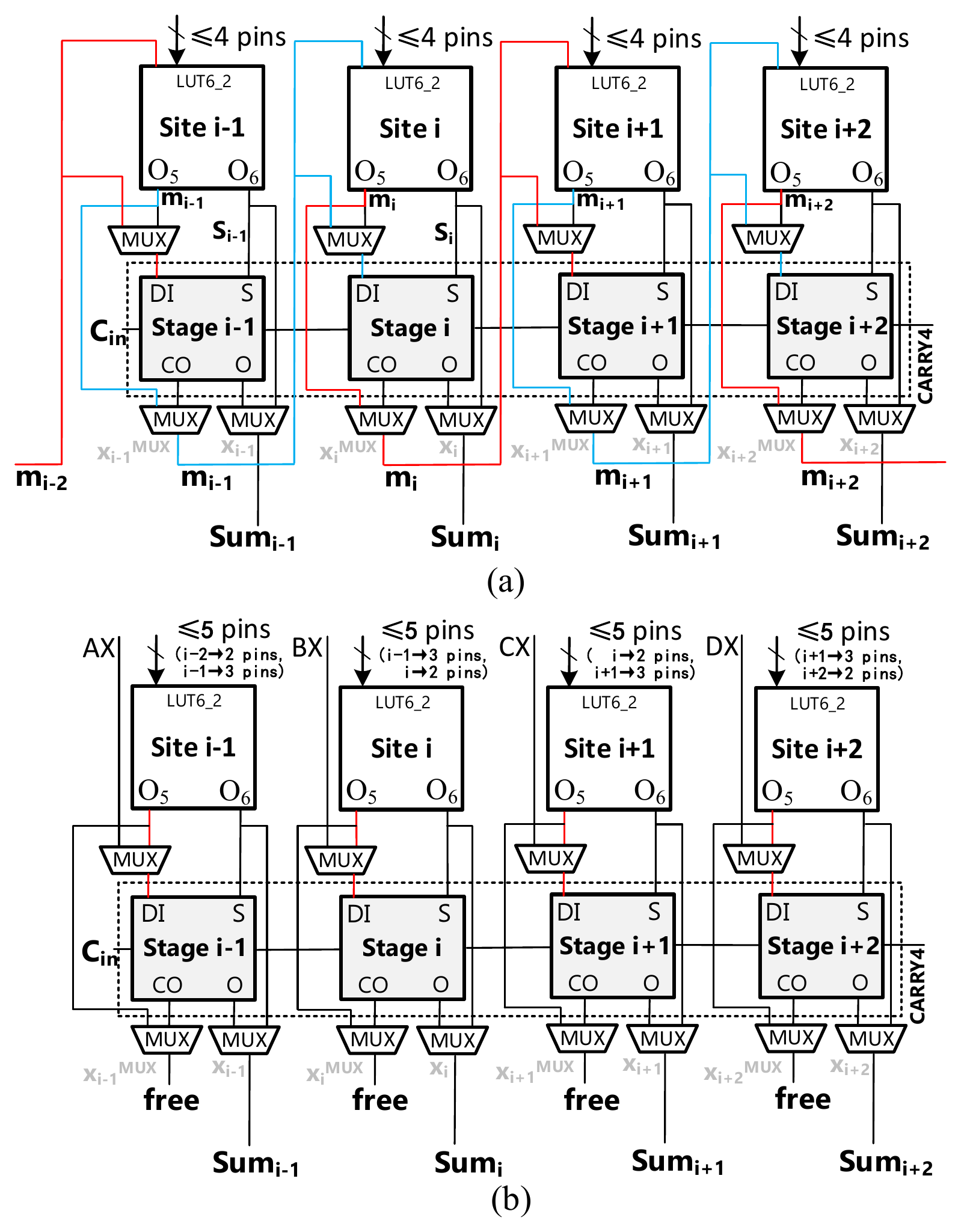}
\caption{The two carry-chain tiles on one \texttt{CARRY4}, drawn as four
consecutive columns $i{-}1,\dots,i{+}2$. Each site's \texttt{O6} drives the
propagate $S$ of its stage. (a)~Dense (D): site $i$ computes its majority bit
$m_i$ on \texttt{O5}, which leaves through $x_i^{\mathrm{MUX}}$ and re-enters
stage $i{+}1$ through the bypass input and one LUT pin (colours alternate
between neighbouring columns). (b)~Fast (F): site $i$ recomputes $m_{i-1}$ on
\texttt{O5} and feeds $DI_i$ inside the site (red), so only the sum leaves.
The top annotations show how the five LUT pins are split between columns
$i{-}1$ and $i$.}
\label{fig:chaintile}
\end{figure}

\subsection{Carry-chain tiles}
\label{sec:chain}

Carry chains perform most of the reduction, and they are where slice and LUT
accounting differ most. To add three heap bits per column, the standard
construction uses $x+y+z = h + 2m$ with $h_i = x_i\oplus y_i\oplus z_i$ and
$m_i=\mathrm{maj}(x_i,y_i,z_i)$. The chain adds $h$ to $m$ shifted by one,
so stage $i$ requires propagate $S_i = h_i\oplus m_{i-1}$ and data
$DI_i = m_{i-1}$. R2 leaves open where $m_{i-1}$ is produced, since $DI_i$
reads either the site's own \texttt{O5} or the bypass input. The two options
yield two legal tiles with one site per column that trade area for delay
(Fig.~\ref{fig:chaintile}).

\emph{The dense tile} maximises the bits each site absorbs. Site $i$
computes $S_i$ on \texttt{O6} and its own majority $m_i$ on \texttt{O5}, and
exports $\mathrm{Sum}_i$ on $x_i$ and $m_i$ on $x_i^{\mathrm{MUX}}$ (R3).
$m_i$ re-enters stage $i+1$ through the bypass input, which feeds
$DI_{i+1}$, and through one LUT pin, since $S_{i+1}$ depends on it. Site $i$
therefore reads only its own column plus $m_{i-1}$, and four of R1's five
shared inputs remain for addends: three heap bits, one raw pair plus two
heap bits, or two raw pairs. A chain over $L$ columns uses $L+1$ sites,
including the termination site. The price is one routing hop out of and back
into the slice per compression level.

\emph{The fast tile} minimises delay. Site $i$ recomputes $m_{i-1}$ on its
own \texttt{O5} and feeds it to $DI_i$ inside the site, so only the sum
leaves the site, and the bypass inputs and $x^{\mathrm{MUX}}$ remain free.
This saves one routing hop and one LUT delay per level. The price is input
capacity: site $i$ reads the addends of columns $i-1$ and $i$, so R1's five
inputs are \emph{shared by adjacent columns}, and the best schedule
alternates $(3,2,3,2,\dots)$ pins per column
(Fig.~\ref{fig:chaintile}b). One more site emits the carry-out into the
heap.

Table~\ref{tab:library} summarises the library. The dense chain removes up to
$1.9$ heap entries per site, compared with $1.0$ for the best column compressor
and $0.6$ for the best sub-product tile. For the same $L{=}15$ span, the fast
chain removes $1.24$ entries per site versus $1.75$ for the dense tile. The
ILP charges each chain its full site count, including termination, and the
packing model reuses free sites in partially occupied slices.

\begin{table}[t]
\centering
\caption{SliceTile library derived from rules R1--R3 (In/Out: heap entries).}
\label{tab:library}
\footnotesize
\setlength{\tabcolsep}{4pt}
\begin{tabular}{llrrrr}
\toprule
Class & Tile & In & Out & Sites & $\delta$/site\\
\midrule
sub-product & $3{\times}3$ & 9 & 6 & 5 & 0.60\\
sub-product & $4{\times}2$, $2{\times}4$ & 8 & 6 & 5 & 0.40\\
sub-product & $3{\times}2$, $2{\times}3$ & 6 & 5 & 3 & 0.33\\
compressor & $(0,3)$, $(1,2)$, $(2,1)$ & 3 & 2 & 1 & 1.00\\
compressor & $(0,5)$ & 5 & 3 & 2 & 1.00\\
chain (dense) & $L{=}7$ & 21 & 9 & 8 & 1.50\\
chain (dense) & $L{=}15$ & 45 & 17 & 16 & 1.75\\
chain (dense) & $L{=}31$ & 93 & 33 & 32 & 1.88\\
chain (fast) & $L{=}15$ & 38 & 17 & 17 & 1.24\\
\bottomrule
\end{tabular}
\end{table}

\section{Slice-Granular ILP}
\label{sec:ilp}

The model keeps the heap-state formulation of compressor-tree
ILPs~\cite{kummkappauf18,iccad25}: integer variables count the blocks used
per compression level and column, and conservation constraints track the
remaining bits. It differs in three respects. (i)~Tiling and compression are
decided jointly, as in~\cite{boettcher23}, over sub-product tiles that absorb
the AND array. (ii)~Carry chains are variables of arbitrary span whose
per-column inputs are bounded by the pin budgets of Sec.~\ref{sec:chain},
rather than fixed-size counters priced per LUT. (iii)~The objective counts
occupied slices through a closed-form packing term instead of LUTs, which
Lemma~\ref{lem:pack} makes exact without tile-to-slice assignment
variables.

\subsection{Variables}

Let the operand widths be $W_a$ and $W_b$, with $N=W_a+W_b$ columns indexed
by $j$. Binary variables $x_{t,i,j}$ place tile $t$ with its corner at array
cell $(i,j)$, while $r_{i,j}$ marks an untiled product cell. Every cell is
covered exactly once,
\begin{equation}
\textstyle\sum_{(t,i',j')\ni(i,j)} x_{t,i',j'} + r_{i,j} = 1 ,
\end{equation}
so tiled regions combine with raw products supplied directly to
compressors. At compression level $s$, integer variables $O_{s,j}$ and
$G_{s,j}$ count raw product pairs and heap bits in column $j$. Variable
$n_{k,s,j}$ counts instances of compressor $k$, $z_{q,s}$ counts carry
chains with span $q=(c,L)$, and $\tau^{g}_{s,j},\tau^{o}_{s,j}$ count the
heap bits and product pairs consumed by chains in column $j$.

\subsection{Constraints}

The tiling sets $G_{0,j}=\sum x_{t,i,j'}[\,\text{tile emits
at }j\,]$ and $O_{0,j}=\sum_{i+j'=j} r_{i,j'}$ at level $0$.
Each level updates the heap:
\begin{align}
O_{s+1,j} &= O_{s,j} - \textstyle\sum_k m_k n_{k,s,j} - \tau^{o}_{s,j},\\
G_{s+1,j} &= G_{s,j} - \textstyle\sum_k g_k n_{k,s,j} - \tau^{g}_{s,j}
             + \Gamma_{s,j},
\end{align}
where $\Gamma_{s,j}$ collects compressor and chain outputs in column $j$.
Availability constraints limit consumption to $O_{s,j}$ and $G_{s,j}$. The
chain input-pin budget of Sec.~\ref{sec:chain} is enforced by
\begin{equation}
\tau^{g}_{s,j} + 2\,\tau^{o}_{s,j} \;\le\;
\textstyle\sum_{q\ni j} \beta_q(j)\, z_{q,s},
\label{eq:pin}
\end{equation}
where $\beta_q(j){=}4$ for dense chains and alternates between 3 and 2 along
fast chains. After the final level, each column holds at most one bit:
$O_{S,j}=0$ and $G_{S,j}\le 1$. The last scheduled chain performs the final
carry-propagate addition, without a separate stage. The number of levels $S$
is fixed per instance. Empty levels consume no sites, so $S$ need only
provide sufficient depth.

\subsection{Slice accounting and objective}
\label{sec:pack}

Let $P$ be the number of LUT sites and carry stages per slice ($P{=}4$ on
7-series, $P{=}8$ on UltraScale+), and let $\Sigma_{\mathrm{ch}}$ and
$\Sigma_{\mathrm{cb}}$ count the sites consumed by chains and by tiles and
compressors. Each chain reserves $\lceil(\text{its sites})/P\rceil$ slices,
$\Lambda$ in total, whose $P\Lambda-\Sigma_{\mathrm{ch}}$ unused sites can
host combinational logic (Sec.~\ref{sec:rpm}). An integer variable $E\ge0$
counts the additional slices:
\begin{equation}
PE \;\ge\; \Sigma_{\mathrm{cb}} - \bigl(P\Lambda-\Sigma_{\mathrm{ch}}\bigr),
\qquad \min\; \Lambda + E .
\label{eq:obj}
\end{equation}
Because $\Lambda$ and $E$ are integer-valued and minimised, \eqref{eq:obj}
evaluates to
$\max\!\bigl(\Lambda,\lceil(\Sigma_{\mathrm{ch}}+\Sigma_{\mathrm{cb}})/P\rceil\bigr)$.
The following library property makes this expression an exact packing cost.

\newtheorem{lemma}{Lemma}
\begin{lemma}
\label{lem:pack}
Consider a slice containing a carry chain that uses stages $0\dots k-1$,
$k<P$. Any SliceTile site can occupy position $j\ge k$ in that slice without
altering the chain's function.
\end{lemma}
\begin{proof}
By R2, position $j$ interacts with the chain only through $S[j]$, which
drives the unused stage $j$. The chain's outputs, $O[0..k-1]$ and $CO[k-1]$,
are independent of $S[j]$. The site retains its full R1 budget because
$DI[j]$ is unconnected, and its full R3 budget because the unused stage
occupies neither output. Multi-site tiles are unaffected because SliceTiles
require no intra-slice connectivity.
\end{proof}

\noindent For netlists assembled from SliceTiles, Lemma~\ref{lem:pack}
establishes that \eqref{eq:obj} is exact within the library's packing model,
and the emitter of Sec.~\ref{sec:rpm} constructs this packing. The model
also predicts when LUT and slice objectives align: if the site-capacity term
dominates $\Lambda$, slice cost follows total site count up to rounding, as
the ablation of Sec.~\ref{sec:ablation} confirms.

\section{Evaluation}
\label{sec:eval}

\subsection{Setup}

All designs are implemented with the same Vivado flow: synthesis,
\texttt{opt\_design}, placement, \texttt{phys\_opt\_design} and routing.
The Virtex-7 results use Vivado~2025.2 on the
\texttt{xc7vx330tffg1157-3} device. The runs added for ILP-LUT's
$S_{\min}$ setting and for other devices use Vivado~2024.2, which reproduces
all ten re-implemented entries of Table~\ref{tab:main} exactly. The
multiplier under test is wrapped in input and output registers whose
primary I/O paths are false paths, so the reported critical path is the
multiplier's. Occupied slices are distinct \texttt{SLICE} sites containing a
LUT, carry or \texttt{MUXF} cell, and LUT area counts distinct occupied LUT
sites. Every \SF{} netlist is verified bit-accurately before emission:
exhaustively for $W_a+W_b\le16$, and by corner cases plus $2\times10^4$
random vectors otherwise. Under three placement/routing directive pairs at
$W{=}16$, slice counts were identical for both \SF{} variants and varied by
two slices for the baseline, and delay by less than \runjitter{}. Repeated
implementations are reported as medians.

Baselines use the authors' released sources. SMApproxLib's recombination
adder supports eight-bit accumulation, so its $16{\times}16$ multiplier
follows the library's recursive construction from four $8{\times}8$
blocks~\cite{smapproxlib}. ILP-LUT trades area for latency through its
compression depth $S$~\cite{iccad25}. We run it at its default $S{=}W/2$ and
at the smallest feasible depth $S_{\min}$ (3 at $W{=}8$, 4 at $W{=}12,16$,
and 2 at $W{=}4$, where both coincide), with the same time limits as \SF{}
(all $S_{\min}$ instances solve to proven optimality within $30$\,s).
The Vivado IP core uses LUT-only construction without pipeline stages, for
both optimisation goals. \SF{} preserves its packing through relative
placement: chains map to vertical runs of slices, combinational tiles fill
unused sites in these runs and then further slices, each primitive receives
an \texttt{RLOC} within one \texttt{U\_SET}, and each unused carry stage's
$S$ is connected to the \texttt{O6} of the tile at its site (R2).
\label{sec:rpm}

\label{sec:fidelity}
\begin{table}[t]
\centering
\caption{Modelled and implemented slice counts for \SF{}-D, with MIP gaps and actual solver runtimes.}
\label{tab:fidelity}
\footnotesize
\setlength{\tabcolsep}{4pt}
\begin{tabular}{lrrrrrr}
\toprule
$W$ & Model & RPM & Free & Error & MIP gap & $t_{\mathrm{ILP}}$\\
 & [slice] & [slice] & [slice] & [\%] & [\%] & [s]\\
\midrule
4 & 3 & 5 & 3 & +67 & 0.0 & 1\\
8 & 12 & 12 & 13 & +0 & 8.6 & 240\\
12 & 26 & 27 & 28 & +4 & 5.4 & 600\\
16 & 46 & 47 & 50 & +2 & 3.9 & 900\\
\bottomrule
\end{tabular}
\end{table}

Table~\ref{tab:fidelity} compares modelled and implemented slice counts,
with each netlist emitted as a relatively placed macro (RPM) and also placed
freely without placement constraints (Free). For \sumwidths{}, the emitted
macro's slice count is within \fidelitybig{} of the objective value. The
residual overhead occurs when \texttt{opt\_design} eliminates constant tiles
from the macro without releasing their sites. Free placement costs
\norlocpenalty{} more slices on average. At $W{=}4$, free placement reaches
the modelled three slices, whereas the macro occupies five.
Table~\ref{tab:main} reports the macro at every width, so its $W{=}4$ entry
for \SF{}-D includes this two-slice overhead.

At $W{=}16$, the model contains $6039$ integer variables, including $3471$
binary tile-placement variables, and $1019$ constraints with
$6.2\times10^4$ nonzeros. Its size grows as $W_aW_b|T| + N|Q|S$. The
protocol permits up to five, ten and thirty minutes at $W{=}8,12,16$ and up
to \widelimit{} for wider instances, and the ILP baseline uses the same
limits. Gurobi~\cite{gurobi} proves optimality at $W{=}4$ in under a second.
Larger runs end at the time limit with the gaps of
Table~\ref{tab:fidelity}, so their incumbents are upper bounds on the
optimum of the SliceTile model. The search considers short, slice-aligned
and boundary chain spans, with $S{=}3$ unless the pin budgets require more.

\subsection{Single instances and the area/delay frontier}
\label{sec:frontier}

\begin{table}[t]
\centering
\caption{Post-route comparison on a Virtex-7 device. Changes are relative to the area-optimised Vivado IP.}
\label{tab:main}
\footnotesize
\renewcommand{\arraystretch}{0.94}
\setlength{\tabcolsep}{1.15pt}
\begin{tabular}{@{}llrrrrrrr@{}}
\toprule
$W$ & Method & LUT & \texttt{CARRY4} & Slices & $\frac{\mathrm{LUT}}{\mathrm{Slice}}$ & $CPD$ & $\Delta$Slice & $\Delta$ADP\\
 & & & & & & [ns] & [\%] & [\%]\\
\midrule
4 & Vivado IP, area & 13 & 2 & 4 & 3.25 & 1.81 &  & \\
 & Vivado IP, speed & 15 & 4 & 5 & 3.00 & 1.74 & +25.0 & -27.7\\
 & ILP-LUT~\cite{iccad25}, $S{=}W/2$ & 13 & 2 & 4 & 3.25 & 2.09 & +0.0 & +1.0\\
 & Ullah~\cite{bwmult} & 12 & 4 & 6 & 2.00 & 1.98 & +50.0 & -31.7\\
 & SMApproxLib~\cite{smapproxlib} & 12 & 4 & 5 & 2.40 & 2.70 & +25.0 & -6.8\\
 & \SF{}-F & 12 & 1 & \textbf{3} & \textbf{4.00} & 1.86 & -25.0 & -61.5\\
 & \SF{}-D & 11 & 2 & 5 & 2.20 & 2.03 & +25.0 & -29.8\\
\midrule
8 & Vivado IP, area & 51 & 8 & 18 & 2.83 & 3.52 &  & \\
 & Vivado IP, speed & 60 & 21 & 21 & 2.86 & 2.80 & +16.7 & -1.8\\
 & ILP-LUT~\cite{iccad25}, $S{=}W/2$ & 55 & 6 & 18 & 3.06 & 4.49 & +0.0 & +35.0\\
 & ILP-LUT~\cite{iccad25}, $S_{\min}$ & 60 & 6 & 20 & 3.00 & 4.00 & +11.1 & +27.1\\
 & Ullah~\cite{bwmult} & 52 & 14 & 17 & 3.06 & 3.90 & -5.6 & +17.4\\
 & SMApproxLib~\cite{smapproxlib} & 56 & 15 & 16 & 3.50 & 4.27 & -11.1 & +21.4\\
 & \SF{}-F & 54 & 7 & 15 & \textbf{3.60} & 3.66 & -16.7 & -8.1\\
 & \SF{}-D & 43 & 7 & \textbf{12} & 3.58 & 4.41 & -33.3 & -11.6\\
\midrule
12 & Vivado IP, area & 125 & 18 & 40 & 3.12 & 3.86 &  & \\
 & Vivado IP, speed & 139 & 45 & 45 & 3.09 & 3.77 & +12.5 & +9.8\\
 & ILP-LUT~\cite{iccad25}, $S{=}W/2$ & 117 & 12 & 39 & 3.00 & 6.35 & -2.5 & +60.5\\
 & ILP-LUT~\cite{iccad25}, $S_{\min}$ & 127 & 12 & 37 & 3.43 & 4.84 & -7.5 & +25.5\\
 & \SF{}-F & 130 & 14 & 34 & \textbf{3.82} & 3.98 & -15.0 & -12.4\\
 & \SF{}-D & 96 & 19 & \textbf{27} & 3.56 & 4.71 & -32.5 & -17.7\\
\midrule
16 & Vivado IP, area & 231 & 36 & 73 & 3.16 & 5.20 &  & \\
 & Vivado IP, speed & 249 & 77 & 77 & 3.23 & 4.21 & +5.5 & -15.7\\
 & ILP-LUT~\cite{iccad25}, $S{=}W/2$ & 203 & 20 & 63 & 3.22 & 7.31 & -13.7 & +19.8\\
 & ILP-LUT~\cite{iccad25}, $S_{\min}$ & 230 & 20 & 68 & 3.38 & 5.08 & -6.8 & -14.2\\
 & Ullah~\cite{bwmult} & 206 & 54 & 61 & 3.38 & 4.97 & -16.4 & -23.7\\
 & SMApproxLib~\cite{smapproxlib} & 238 & 66 & 71 & 3.35 & 6.08 & -2.7 & +13.9\\
 & \SF{}-F & 244 & 28 & 62 & \textbf{3.94} & 4.38 & -15.1 & -29.4\\
 & \SF{}-D & 176 & 31 & \textbf{47} & 3.74 & 5.53 & -35.6 & -32.4\\
\bottomrule
\end{tabular}
\end{table}

Table~\ref{tab:main} compares implementations with the Vivado IP core.
Slice counts are from the area-oriented run, whereas the area-delay product
(ADP) uses both factors from the same timing-closed run. Averaged over
\sumwidths{}, \SF{}-D occupies \vendslicegain{} fewer slices than the
area-optimised Vivado IP and \mainslicegain{} fewer than ILP-LUT at its
default depth.

ILP-LUT's delay depends on its depth $S$. At $S{=}W/2$ it is slower than
the area-oriented IP core at every width. At $S_{\min}$, its delay falls by
\ilplatcpdlo{}--\ilplatcpdhi{} for \ilplatlutlo{}--\ilplatluthi{} more
LUTs, and it overtakes that core only at $W{=}16$. The IP core therefore
provides the stronger delay baseline. Relative to its area setting, \SF{}-D
combines the slice reduction with \vendcpdcost{} higher delay and a
\vendadpgain{} lower ADP, and it occupies \vendspeedslicegain{} fewer
slices than the speed setting. \SF{}-F averages \vendfslicegain{} fewer
slices, \vendfcpd{} lower delay and a \vendfadpgain{} lower ADP than the
area setting.

\SF{} fills an average of \sfdensity{} of the four sites per slice, compared
with \densitylo{}--\densityhi{} for the LUT-optimised generators. The
hand-designed libraries~\cite{smapproxlib,bwmult} allocate one carry chain
per partial-product row or leaf multiplier, reserving slices before their
LUT sites are filled, as their \texttt{CARRY4} counts show. \SF{}-D also has
the lowest LUT count at every width, because dense chain tiles remove up to
$1.9$ heap entries per site and sub-product tiles absorb the AND array.

\begin{table}[t]
\centering
\caption{Operand-width scaling and ablation results for \SF{} (Sec.~\ref{sec:ablation}). Ablation values are occupied slices.}
\label{tab:sf}
\footnotesize
\renewcommand{\arraystretch}{0.94}
\setlength{\tabcolsep}{3.0pt}
\begin{tabular}{rrrrrrrrrrr}
\toprule
 & \multicolumn{3}{c}{\SF{}-D} & \multicolumn{3}{c}{\SF{}-F} & \multicolumn{4}{c}{Ablation, slices}\\
\cmidrule(lr){2-4}\cmidrule(lr){5-7}\cmidrule(lr){8-11}
$W$ & LUT & Slices & CPD & LUT & Slices & CPD & A & B & C & D\\
 & & & [ns] & & & [ns] & & & & \\
\midrule
4 & 11 & 5 & 2.03 & 12 & 3 & 1.86 & 4 & 3 & 3 & 5\\
8 & 43 & 12 & 4.41 & 54 & 15 & 3.66 & 18 & 12 & 13 & 12\\
12 & 96 & 27 & 4.71 & 130 & 34 & 3.98 & 39 & 28 & 28 & 27\\
16 & 176 & 47 & 5.53 & 244 & 62 & 4.38 & 63 & 54 & 50 & 47\\
20 & 278 & 75 & 5.76 & 391 & 103 & 4.67 & 108 & 77 & 76 & 75\\
24 & 407 & 108 & 6.43 & 514 & 134$^{\dagger}$ & 5.69 & 159 & 113 & 109 & 108\\
\bottomrule
\end{tabular}
\par\vspace{2pt}
{\scriptsize\raggedright A: published library, LUT objective. B: $+$SliceTile library. C: $+$slice-count objective. D: $+$explicit packing. $\dagger$~$S{=}4$ compression levels.\par}
\end{table}

At every width in Table~\ref{tab:main}, \SF{}-F occupies fewer slices and
has lower delay than ILP-LUT in both settings, and \SF{}-D does so against
its default setting for \sumwidths{}. Averaged over \sumwidths{}, \SF{}-F
uses \flatslicegain{} fewer slices than ILP-LUT at $S_{\min}$ with
\flatcpdgain{} lower delay. The same dominance holds against the
hand-designed carry array of Ullah \emph{et al.}~\cite{bwmult} at $W{=}4$
and $W{=}8$. At $W{=}16$, the two variants bracket it: \SF{}-D is
\bwsixteenarea{} smaller at \bwsixteenslow{} higher delay, and \SF{}-F has
\bwsixteenfast{} lower delay at comparable area.

The single differing library entry explains this trade-off: the fast tile
saves one routing hop and one LUT delay per level, while the dense tile's
extra route buys four input pins per column. Table~\ref{tab:sf} extends both
variants to \scalewmax{}. For $W\ge8$, the fast variant reduces delay by
\scalecpdlo{}--\scalecpdhi{} relative to the dense variant while using
$24\%$--$37\%$ more slices. At \scaledeepw{}, its three- and two-pin budget
requires a fourth compression level, reducing its delay advantage from
\scaledeepbefore{} at $W{=}20$ to \scaledeepafter{}.

\subsection{Ablation experiments}
\label{sec:abl}
\label{sec:ablation}

The ablation in Table~\ref{tab:sf} starts from the published library with a
LUT objective (A) and adds, in turn, the SliceTile library (B), the
slice-count objective (C) and explicit packing (D). Most of the improvement
comes from enforcing slice legality in the library: averaged over
\ablwidths{}, A occupies \libgain{} more slices than B. Within the
slice-legal candidate set, LUT and slice objectives become nearly aligned,
as the model predicts: when the site-capacity term dominates
$\max(\Lambda,\lceil\Sigma/P\rceil)$, with
$\Sigma=\Sigma_{\mathrm{ch}}+\Sigma_{\mathrm{cb}}$, total site count largely
determines slice cost, and B, which breaks LUT ties by slice count, differs
from C by \objgain{} on average. Finally, C occupies \rpmgain{} more slices
than D, showing that explicit packing preserves the model's benefit during
implementation.

\subsection{CNN accelerator case study}
\label{sec:accel}

\begin{figure}[t]
\centering
\input{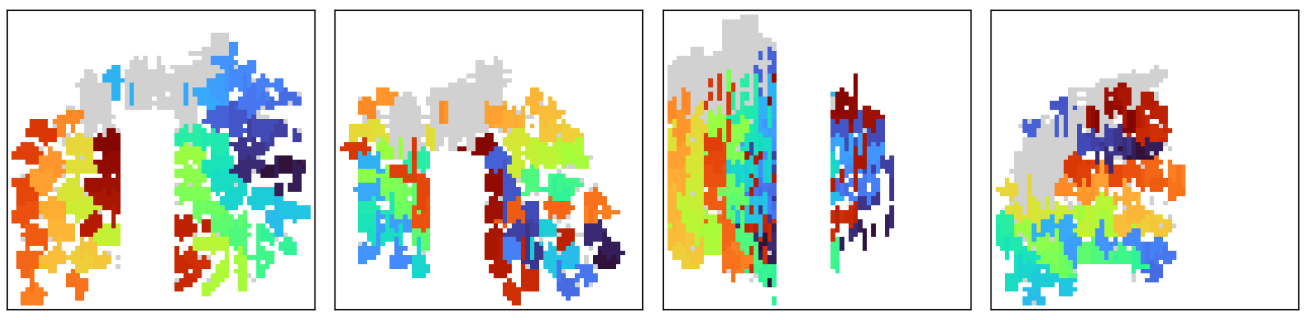}
\caption{Slice placement of the $8{\times}8$ PE array at a common scale.
Colours distinguish PEs, and grey marks surrounding logic.}
\label{fig:floor}
\end{figure}

We replace the multiplier of each processing element
(\texttt{assign mult\_out = a * b}) in the systolic array of
DNNWeaver2~\cite{dnnweaver}, an open-source FPGA CNN accelerator, configured
as an $8{\times}8$ array of unsigned 8-bit PEs with DSP inference disabled.
All other logic follows the published design.

Replacing the tool-inferred multiplier with \SF{}-D reduces the whole
design's slice count by \accelgain{}, and by \accelvsbest{} relative to the
best published library~\cite{iccad25,smapproxlib,bwmult}, while achieving the
lowest LUT count (Table~\ref{tab:accel}). The accumulator and
operand-forwarding logic also contribute to the pipeline's critical path,
limiting the delay spread across all six implementations to less than
\accelspread{}. \SF{}-F matches the fastest implementation while reducing
slice count by \accelfastgain{}. Fig.~\ref{fig:floor} shows the
footprints: the PE logic of \SF{}-D spans a \floorbox{} slice region,
\floorboxratio{} of the published design's \floorboxbase{}.

\begin{table}[t]
\centering
\caption{DNNWeaver2 $8{\times}8$ PE array per multiplier.}
\label{tab:accel}
\footnotesize
\renewcommand{\arraystretch}{0.94}
\setlength{\tabcolsep}{2pt}
\begin{tabular}{@{}lrrrrrr@{}}
\toprule
Multiplier & LUT & \texttt{CARRY4} & Slices & PE slices & CPD & $\Delta$Slice\\
 & & & & & [ns] & [\%]\\
\midrule
DNNWeaver2, published ($*$) & 6311 & 1022 & 1867 & 1620 & 6.44 & \\
ILP-LUT~\cite{iccad25} & 5411 & 710 & 1541 & 1299 & 6.84 & -17.46\\
Ullah~\cite{bwmult} & 5219 & 1278 & 1514 & 1288 & 6.58 & -18.91\\
SMApproxLib~\cite{smapproxlib} & 5421 & 1342 & 1561 & 1345 & 6.81 & -16.39\\
\SF{}-F & 5347 & 830 & 1517 & 1281 & 6.44 & -18.75\\
\SF{}-D & 4643 & 830 & \textbf{1321} & 1087 & 6.73 & -29.24\\
\bottomrule
\end{tabular}
\end{table}

\section{Discussion}
\label{sec:discussion}

\begin{table}[t]
\centering
\caption{Average change [\%] of \SF{} on six devices.}
\label{tab:devices}
\footnotesize
\renewcommand{\arraystretch}{0.94}
\setlength{\tabcolsep}{3.2pt}
\begin{tabular}{lrrrrrrrr}
\toprule
 & \multicolumn{2}{c}{D vs.\ IP} & \multicolumn{2}{c}{F vs.\ IP} & \multicolumn{2}{c}{D vs.\ ILP} & \multicolumn{2}{c}{F vs.\ ILP}\\
\cmidrule(lr){2-3}\cmidrule(lr){4-5}\cmidrule(lr){6-7}\cmidrule(lr){8-9}
Device & Sl. & CPD & Sl. & CPD & Sl. & CPD & Sl. & CPD\\
\midrule
Virtex-7 (-3) & -34 & +18 & -16 & -3 & -30 & -17 & -14 & -13\\
Artix-7 (-1) & -31 & +17 & -12 & -7 & -29 & -13 & -16 & -18\\
Zynq-7000 (-1) & -30 & +14 & -10 & -10 & -30 & -11 & -16 & -17\\
Kintex-7 (-2) & -31 & +18 & -12 & -7 & -26 & -16 & -19 & -16\\
\midrule
Zynq US+ (-2) & -39 & +12 & -23 & -9 & -42 & -13 & -32 & -5\\
Kintex US+ (-2) & -39 & +15 & -22 & -17 & -43 & -7 & -31 & -18\\
\bottomrule
\end{tabular}
\end{table}

\textit{Other devices.}\label{sec:devices} To test whether
the gains depend on one device, we re-implemented every design on three
further 7-series devices and on two UltraScale+ devices.
Table~\ref{tab:devices} compares, averaged over \sumwidths{}, \SF{}-D with
the area-oriented IP core and with ILP-LUT at its default depth, and \SF{}-F
with the same core and with ILP-LUT at $S_{\min}$. The 7-series devices share the slice of
Fig.~\ref{fig:slice} and reuse the same netlists. An UltraScale+ slice
couples eight LUT sites to one \texttt{CARRY8}, and R1--R3 hold
unchanged~\cite{ug574}. Porting \SF{} therefore sets $P{=}8$
in~\eqref{eq:obj} and Lemma~\ref{lem:pack}, emits \texttt{CARRY8}
primitives and re-solves the ILPs with unchanged time limits. The IP cores
are regenerated for each device, and Vivado retargets the baselines'
\texttt{CARRY4} cells.

On the three added 7-series devices, the results track Virtex-7
(Table~\ref{tab:devices}): \SF{}-D occupies \svDipS{} fewer slices than the
area-oriented IP at \svDipC{} higher delay, and \SF{}-F \svFipS{} fewer at
\svFipC{} lower delay, and \SF{}'s slice counts stay within two slices of
Virtex-7. On UltraScale+, the macros reproduce the $P{=}8$ model within
one slice, except \SF{}-D at $W{=}16$ (25--26 instead of 23 slices), where
\texttt{opt\_design} again restructures constant tiles. The gains grow:
\SF{}-D occupies \usDipS{} fewer slices than the area-oriented IP at
\usDipC{} higher delay, \SF{}-F \usFipS{} fewer at \usFipC{} lower delay,
and \SF{}-F uses \usFlatS{} fewer slices than ILP-LUT at $S_{\min}$.
\SF{} fills $7.4$ of the eight sites per slice on average, against $5.1$
for the baselines.

\textit{Other fabrics.} R1--R3 abstract properties that other FPGAs share in
different forms. Intel ALMs pair two adaptive LUTs with two full adders and
share eight inputs between them~\cite{intelalm}, which changes the function
budget (R1) and the carry coupling (R2) but not their role. Microchip and
Lattice fabrics couple 4-input LUTs to one carry bit each. Porting
re-derives the library by the same enumeration, sets $P$ to the cluster's
carry width and maps the emitter to the vendor's primitives, as for
UltraScale+, while the ILP itself is unchanged. A LUT count is vendor-neutral, but
Fig.~\ref{fig:motiv} shows that it does not predict occupied area even
within one vendor.

\textit{Optimality and search.} The ILP is optimal, up to the reported MIP
gap, only with respect to its cost model, so its value rests on the model's
fidelity. Because the emitted macro occupies within \fidelitybig{} of the
modelled slices for \sumwidths{} (Table~\ref{tab:fidelity}), a better
objective is a better implementation. Metaheuristics or reinforcement
learning, as used for ASIC compressor trees~\cite{rlmul}, could search the
same space with the same exact cost and may scale further, but they provide
no bound, whereas the MIP gap bounds the distance to the model optimum.
\anytimetext{}

\section{Conclusion}

\SF{} bases FPGA multiplier synthesis on slice legality, from library
construction through a single slice-cost ILP to an emitted packing. The
dense variant trades delay for the smallest area, whereas the fast variant is
smaller and faster than ILP-LUT in both settings and than the area-oriented
IP core on average. Future work includes timing-driven tile selection, other
fabrics and other operators.

\section*{Acknowledgment}
This research was supported in part by the National Key Research and Development Program of China (No.2025YFB3003200).

\newpage
\balance

\end{document}